\documentclass[11pt,a4paper]{article}
\usepackage[utf8]{inputenc}
\usepackage[T1]{fontenc}
\usepackage{lmodern}
\usepackage[english]{babel}
\usepackage[margin=2.5cm]{geometry}
\usepackage{amsmath,amssymb}
\usepackage{graphicx}
\usepackage{booktabs}
\usepackage{multirow}
\usepackage[dvipsnames]{xcolor}
\usepackage{authblk}
\usepackage{hyperref}
\hypersetup{colorlinks=true, urlcolor=black, citecolor=blue, linkcolor=black}

\newcommand{\gab}{g_{ab}}
\newcommand{\gst}{g_{ab}^*}

\title{Interaction-driven quantum Otto engines in a binary Bose--Einstein condensate:\\ mode competition near the miscibility transition}
\author{Mehmet G\"unay\thanks{\href{mailto:gunaymehmt@gmail.com}{gunaymehmt@gmail.com}, ORCID: \url{https://orcid.org/0000-0001-8820-3520}}}
\affil{Department of Nanoscience and Nanotechnology, Faculty of Arts and Science,\\ Burdur Mehmet Akif Ersoy University, Burdur, 15030, T\"urkiye}
\date{}

\begin{document}
\maketitle

\begin{abstract}
We study quantum Otto engines with a two-species Bose–Einstein condensate in a double-well potential as the working medium. The system undergoes a mixing–demixing quantum phase transition as the interspecies interaction increases. Using exact diagonalization and an effective two-oscillator model, we compare cycles driven by the interspecies interaction with those driven by the tunneling amplitude. In the mixed phase, increasing the interspecies interaction softens one collective mode while stiffening the other. As a result, the stiff mode consumes part of the work produced by the soft mode. Operating close to the critical point reduces this effect, but finite-size effects and critical slowing down limit both efficiency and power. In the separated phase, interaction-driven cycles achieve higher efficiencies with little dependence on the stroke duration. We also find that reaching the adiabatic limit requires impractically long stroke times for some cycles. Our results show that whether quantum criticality improves engine performance depends on how the engine is driven.
\end{abstract}


\section{Introduction}
\label{sec:intro}
Quantum heat engines provide a way to study thermodynamics in systems with a few degrees of freedom \cite{Quan2007,Kosloff2017,Myers2022}. Several proposals and experiments have been reported for heat engines based on single trapped ions \cite{Abah2012,Rossnagel2016}. Ultracold atomic gases are also suitable for studying quantum heat engines because their interactions can be controlled experimentally, for example, using a Feshbach resonance. Quantum heat engines based on atomic collisions \cite{Bouton2021} and the BEC--BCS crossover in a Fermi gas \cite{Koch2023} have been experimentally realized. Heat engines based on bosons in double-well potentials \cite{Fialko2012} and tunnel-coupled one-dimensional Bose gases \cite{Nautiyal2024} have also been studied theoretically.

Many-body systems used as working media can also undergo quantum phase transitions. Near a critical point, the energy gap closes, and a small change in the control parameter can lead to a large change in the compression ratio. It has been suggested that quantum heat engines operating near a critical point can approach Carnot efficiency at finite power \cite{Campisi2016}. The Lipkin--Meshkov--Glick (LMG) model \cite{Lipkin1965}, which can describe a single-species condensate in a double-well potential, has been studied as the working medium of quantum Otto engines \cite{Cakmak2016,Ma2017,Kloc2019}. Previous studies on coupled working media have shown that the engine efficiency is bounded by the efficiencies of the individual modes when both operate as engines. The efficiency can be reduced when one of the modes does not operate as an engine \cite{Thomas2017}. The efficiency of coupled harmonic oscillators at maximum power has also been studied \cite{Wang2015}. Moreover, level crossings and nearly degenerate energy levels can affect the performance of many-body heat engines in both adiabatic and finite-time cycles \cite{Hartmann2020,Xu2024}.

In this work, we consider a two-species Bose--Einstein condensate in a double-well potential \cite{Qiu2010,Ng2005,Gunay2020}, see Figure~\ref{fig:fig1}(a). The system is described by two pseudospins coupled through the interspecies interaction $\gab$. When this interaction exceeds a critical value $\gst$, the two species become spatially separated \cite{Gunay2020,Lingua2016}. In the absence of intraspecies interactions, the same Hamiltonian describes two atomic ensembles coupled through virtual photon exchange. This system exhibits a Dicke-like phase transition \cite{Zheng2011,Gunay2019}. The Hamiltonian can also be mapped onto the two-species Bose--Hubbard dimer \cite{Lingua2016,Lingua2018}.

Since the interspecies interaction $\gab$ can be controlled using a Feshbach resonance, it can be used as the control parameter of a quantum Otto cycle. Here, we compare interaction-driven and tunneling-driven cycles and investigate the effect of the mixing--demixing phase transition on engine performance.

In the mixed phase, the sum of the squared normal-mode frequencies is independent of $\gab$. Therefore, one mode acts as a refrigerator while the other produces work. This considerably reduces the efficiency of cycles starting from uncoupled species. Operating near the critical point reduces the contribution of the refrigerator mode, but finite-size effects and critical slowing down limit the improvement in efficiency and power. In the separated phase, however, interaction-driven cycles have higher efficiencies that are independent of the stroke duration within the range considered. We also find that the stroke time required to reach the adiabatic limit increases with the number of atoms. These results apply to the models discussed above.

\section{Model}
\label{sec:model}
\subsection{Two pseudospins}
We consider a two-species Bose--Einstein condensate in a symmetric double-well potential within the two-mode approximation \cite{Qiu2010,Gunay2020}. The number of atoms in each species is denoted by $N_a$ and $N_b$. Using the Schwinger pseudospin representation with $j_\alpha=N_\alpha/2$, the Hamiltonian can be written, apart from constant terms, as \cite{Gunay2020}
\begin{equation}
\label{eq:H}
H=\sum_{\alpha=a,b}\left(t_\alpha J_{\alpha z}+g_\alpha J_{\alpha x}^{2}\right)+2\gab J_{ax}J_{bx},
\end{equation}
where $t_\alpha$ is the tunneling amplitude, $g_\alpha$ is the intraspecies interaction, and $\gab$ is the interspecies interaction. The operator $J_{\alpha x}$ describes the population imbalance between the two wells.

For $g_\alpha=0$, Eq.~(\ref{eq:H}) reduces to the Hamiltonian of two coupled atomic ensembles studied in Refs.~\cite{Zheng2011,Gunay2019}. The two-species Bose--Hubbard dimer is obtained by setting $t_\alpha=-2J_\alpha$, $g_\alpha=U_\alpha$, and $\gab=W$ \cite{Lingua2016}.

The Hamiltonian has parity symmetry with the parity operator $\exp[i\pi(J_{az}+J_{bz})]$. For identical species, it is also invariant under the exchange of species $a$ and $b$. The system undergoes a mixing--demixing phase transition at the critical interaction strength \cite{Gunay2020}
\begin{equation}
\label{eq:gstar}
\gst=\frac{1}{2}\sqrt{\left(\frac{t_a}{j_a}+2g_a\right)\left(\frac{t_b}{j_b}+2g_b\right)}.
\end{equation}
The two species are mixed for $\gab<\gst$ and spatially separated for $\gab>\gst$.

Unless otherwise stated, we consider identical species with $N_a=N_b=N$, $g_a=g_b=g$, and $t_a=t_b=t$. Energies and times are expressed in units of $g$ and $\hbar/g$, respectively, and we set $\hbar=k_B=1$. We choose $t/(gj)=20/3$, which gives $t=100$ and $\gst\simeq4.33$ for $N=30$. When varying the number of atoms, we scale the tunneling amplitude and bath temperatures by $N/30$ to keep the corresponding dimensionless parameters fixed. The stroke times are scaled by $30/N$.
\subsection{Normal modes and mode competition}
In the mixed phase, the Holstein--Primakoff transformation \cite{Holstein1940} reduces the Hamiltonian in Eq.~(\ref{eq:H}) to that of two coupled harmonic oscillators. The normal-mode frequencies are given by \cite{Gunay2020}
\begin{equation}
\label{eq:modes}
\Omega_{\pm}^{2}=\omega_{+}\pm\sqrt{\omega_{-}^{2}+4\tilde g_{ab}^{2}t_a t_b},\qquad
\omega_{\pm}=\tilde g_a t_a\pm\tilde g_b t_b+\frac{1}{2}(t_a^{2}\pm t_b^{2}),
\end{equation}
where $\tilde g_\alpha=g_\alpha j_\alpha$ and $\tilde g_{ab}=\gab\sqrt{j_a j_b}$. As the interspecies interaction increases, the frequency of the soft mode $\Omega_-$ decreases and vanishes at $\gst$. From Eq.~(\ref{eq:modes}), we obtain
\begin{equation}
\label{eq:sumrule}
\Omega_{+}^{2}+\Omega_{-}^{2}=2\omega_{+}.
\end{equation}
The sum of the squared frequencies is independent of $\gab$. Thus, at fixed $t_\alpha$ and $g_\alpha$, a decrease in one mode frequency is always accompanied by an increase in the other. For identical species, the normal-mode frequencies take the simple form $\Omega_\pm=\Omega_0\sqrt{1\pm x}$, where $\Omega_0^{2}=t(t+2gj)$ and $x=\gab/\gst$.

Equation~(\ref{eq:modes}) is obtained to leading order in the large-$N$ expansion. To ensure that the oscillator occupations remain small compared with $N$, we first take the limit $N\to\infty$ at fixed $t/(gj)$ and $T/N$, and then consider the high-temperature limit.

Above $\gst$ the oscillators are expanded around displaced minima \cite{Emary2003,Zheng2011,Gunay2020}. The resulting quadratic Hamiltonian, for general unequal species, is given in the Appendix.

\begin{figure}[h!]
\centering
\includegraphics[width=\linewidth]{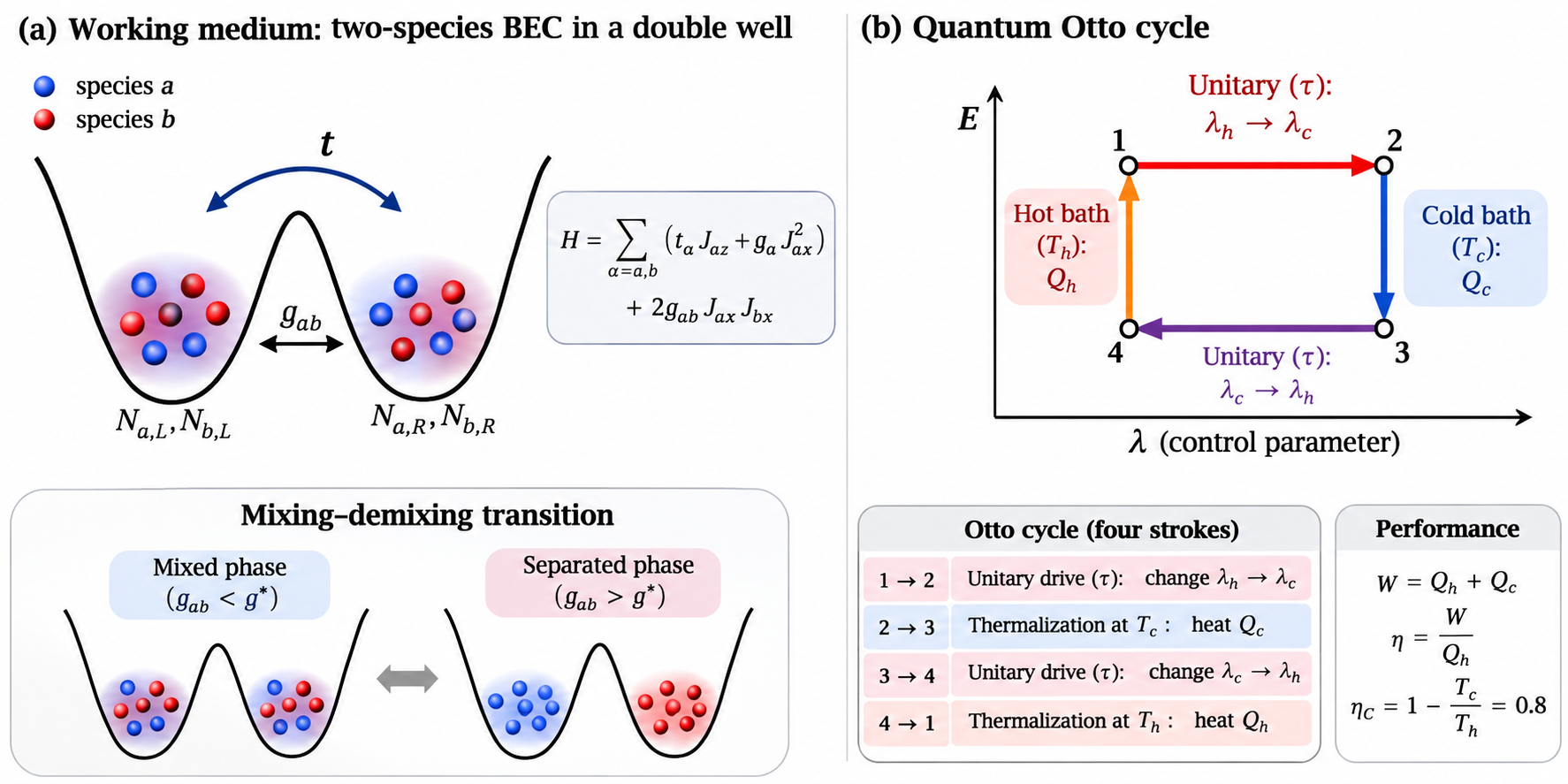}
\caption{Schematic representation of the working medium and the quantum Otto cycle. (a) Two-species Bose--Einstein condensate confined in a symmetric double-well potential. Blue and red circles represent species $a$ and $b$, respectively. The two species are mixed for $\gab<\gst$ and spatially separated for $\gab>\gst$. (b) Quantum Otto cycle consisting of two unitary strokes, during which the control parameter $\lambda$ is varied, and two thermalization strokes at fixed $\lambda$. The working medium absorbs heat $Q_h$ from the hot bath at temperature $T_h$ and releases heat to the cold bath at temperature $T_c$. The net work output is $W=Q_h+Q_c$.}
\label{fig:fig1}
\end{figure}

\section{Otto cycle and treatment of the strokes}
\label{sec:cycle}
The working medium of the quantum Otto engine is a two-species Bose--Einstein condensate confined in a double-well potential, as shown in Figure~~\ref{fig:fig1}(a). The quantum Otto cycle consists of four strokes \cite{Quan2007,Kosloff2017}, illustrated in Figure~~\ref{fig:fig1}(b). At point 1, the system is in thermal equilibrium with the hot bath at temperature $T_h$ with control parameters $\lambda_h$. During the first stroke ($1\to2$), the system is isolated from the baths and evolves unitarily as the control parameters change from $\lambda_h$ to $\lambda_c$. During the second stroke ($2\to3$), the system exchanges heat $Q_c$ with the cold bath at temperature $T_c$ while the control parameters remain fixed. In the third stroke ($3\to4$), the system is again isolated, and the control parameters are changed back to $\lambda_h$. During the final stroke ($4\to1$), the system absorbs heat $Q_h$ from the hot bath and returns to its initial thermal state. No heat is exchanged during the unitary strokes, and no work is performed during the thermalization strokes. The net work output is $W=Q_h+Q_c$, and the efficiency is $\eta=W/Q_h$. We consider two sets of bath temperatures, $(T_h,T_c)=(50,10)$ and $(150,30)$, scaled by $N/30$. Both give a Carnot efficiency of $\eta_C=1-T_c/T_h=0.8$.

We consider four driving protocols. In P1, $\gab$ is increased from zero to $x\gst$ at fixed $t=100$ in the mixed phase. In P2, the tunneling amplitude $t$ is decreased while keeping $\gab=0$. In P3, $t$ is decreased while maintaining $\gab=0.9(t+2gj)/(2j)$, so that both normal-mode frequencies change by the same factor. In P4, $\gab$ is decreased within the separated phase from $3\gst$ to $x_c\gst$, where the cold end point $x_c$ is varied in Figure~\ref{fig:fig2}a ($1.15\leq x_c\leq2.7$) and fixed to $x_c=1.5$ elsewhere. The parameters are given for $N=30$. We also study cycles between $x_h\gst$ and $x_c\gst$ near the critical point.
\textit{Adiabatic cycles.} In an ideal quantum Otto cycle, the populations of the energy levels remain unchanged during the unitary strokes. To identify the corresponding energy levels at the two ends of each stroke, we order the eigenstates by energy within each symmetry sector. These sectors are determined by parity and, for identical species, exchange symmetry. The net work is then given by
\begin{equation}
\label{eq:Wideal}
W=\sum_{n}\left(E_n^{h}-E_n^{c}\right)\left(p_n^{h}-p_n^{c}\right),
\end{equation}
where $E_n^{h,c}$ are the energy levels at $\lambda_{h,c}$ and $p_n^{h,c}$ are the corresponding Gibbs populations.

\textit{Finite-time cycles.} For strokes of finite duration $\tau$, we solve the Schr\"odinger equation separately in each symmetry sector. The control parameters are varied linearly in time. The time evolution operator is calculated by dividing each stroke into small time intervals and evaluating the matrix exponential in each interval. We use 3000 time steps for $\tau<500$ and 6000 for $\tau\geq500$. For $N=10$ and $20$, doubling the number of time steps at $\tau=10^{4}$ changes the efficiency by at most $2\times10^{-4}$. We assume complete thermalization at both baths.

\textit{Power.} The power output is defined as
\begin{equation}
P=\frac{W}{2\tau+2\tau_B},
\end{equation}
where $\tau_B$ is the time spent in contact with each bath. We use $\tau_B=1$ in units of $\hbar/g$, scaled by $30/N$, and also consider $\tau_B=10$. For $\tau_B=0$, no finite maximum of power is found in the range studied, since the engine can produce work even in the sudden-quench limit.

\textit{Two-oscillator model.} For the two harmonic modes, the work produced in an ideal adiabatic cycle is
\begin{equation}
\label{eq:Wosc}
W=\sum_{k=\pm}\left(\Omega_k^{h}-\Omega_k^{c}\right)
\left[\bar n(\Omega_k^{h},T_h)-\bar n(\Omega_k^{c},T_c)\right],
\end{equation}
where $\bar n(\Omega,T)=1/(e^{\Omega/T}-1)$ is the mean thermal occupation of a harmonic oscillator. For finite-time strokes, we solve the equations of motion for the second moments of each normal mode using the same linear ramps. For identical species, the two normal modes remain decoupled throughout the cycle in the mixed phase.


\section{Results}
\label{sec:results}

\subsection{Competition between the normal modes}
\label{sec:bound}

We first consider P1, where the two species are initially uncoupled and the interspecies interaction is increased during the first stroke. As follows from Eq.~(\ref{eq:sumrule}), the frequency of the soft mode decreases while that of the stiff mode increases. In the engine regime, the soft mode produces work, but the stiff mode consumes part of this work. This reduces the efficiency of the engine. A similar effect has been discussed for coupled quantum heat engines in Ref.~\cite{Thomas2017}.

In the high-temperature limit, the mean occupation of a harmonic oscillator is approximately $\bar n\simeq T/\Omega$. Using Eq.~(\ref{eq:Wosc}), the efficiency of P1 can be written as
\begin{equation}
\label{eq:etacl}
\eta(x)=
\frac{2(1+\tau_T)-\tau_T(r_+^{-1}+r_-^{-1})-(r_++r_-)}
{2-\tau_T(r_+^{-1}+r_-^{-1})},
\end{equation}
where $r_\pm=\sqrt{1\pm x}$ and $\tau_T=T_c/T_h$. For small $x$, the net work is given by
\begin{equation}
\frac{W}{T_h}\simeq\frac{x^2}{4}(1-3\tau_T).
\end{equation}
The engine produces positive work only for $T_c/T_h<1/3$ in the high-temperature limit. Even below this value, the efficiency is much lower than the Carnot efficiency. For example, the maximum efficiency is only about $0.02$ at $T_c/T_h=0.2$.

The situation changes when both ends of the cycle are close to the critical point. In this region, the soft-mode frequency changes rapidly with $\gab$, whereas the stiff-mode frequency changes only slightly. The work consumed by the stiff mode is therefore smaller. As shown in Figure~~\ref{fig:fig2}(c), these cycles can operate over a wider range of bath temperatures and reach higher efficiencies than cycles starting from uncoupled species. In the quantum two-oscillator model, the efficiency reaches about $0.48$ for a cycle between $0.9\gst$ and $0.99\gst$ at $T_c/T_h=0.2$.

\subsection{Comparison of the driving protocols}

\begin{figure}[h!]
\centering
\includegraphics[width=\linewidth]{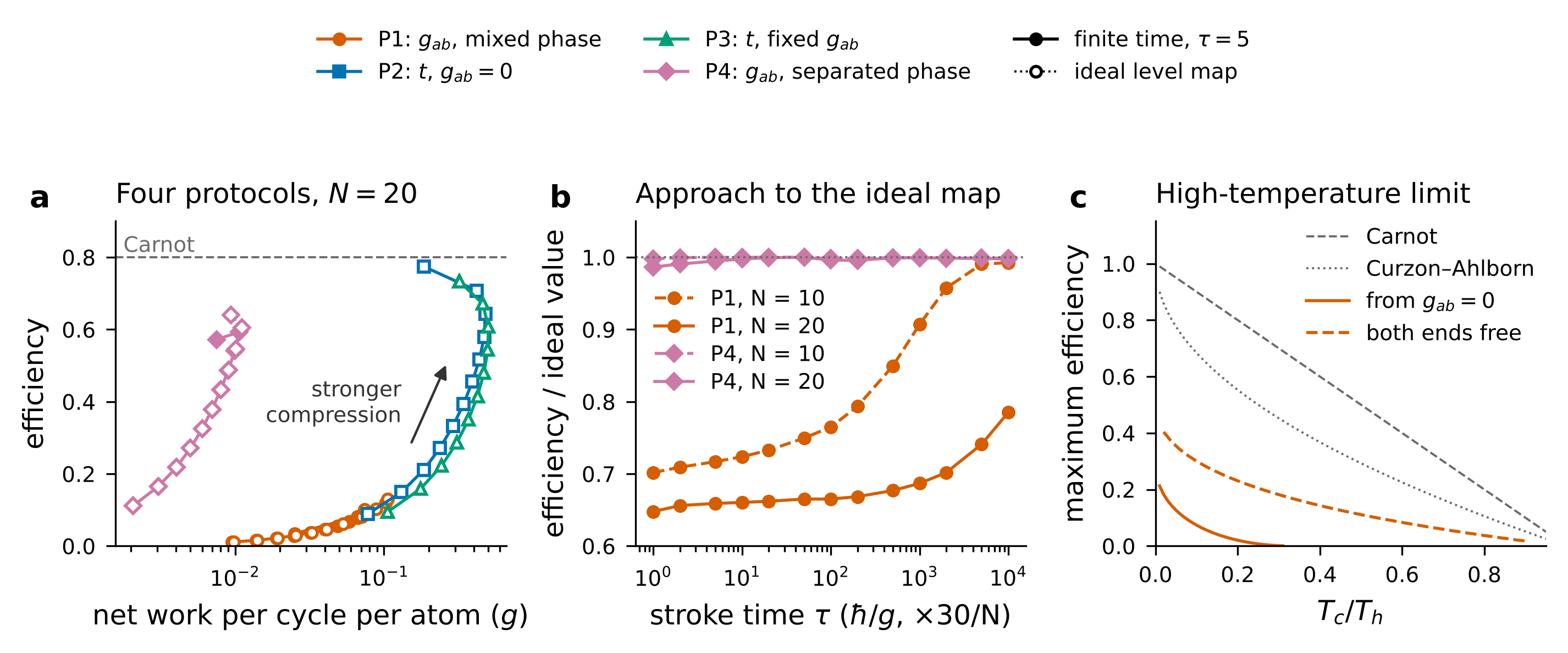}
\caption{(a) Efficiency against net work per cycle per atom for the four driving protocols (Section~\ref{sec:cycle}), for $N=20$ and $T_h/T_c=50/10$ (times $N/30$). Filled symbols and solid lines: finite-time dynamics with $\tau=5$; open symbols and dotted lines: ideal level map. Efficiency is shown only where the work is positive; the dashed line is the Carnot efficiency. Each curve is parametrised by the cold end point of the cycle; the arrow marks stronger compression along P2. The efficiency grows with the compression while the work first grows and then falls to zero at the positive-work threshold, so the curves turn back towards low work; they are not hysteresis loops. (b) Finite-time efficiency divided by its ideal-map value against stroke time for P1 ($\gab$ from 0 to $0.88\gst$, $T_h/T_c=50/10$) and P4 ($3\gst$ to $1.5\gst$, $T_h/T_c=150/30$), for $N=10$ and $20$. (c) Maximum efficiency of $\gab$ cycles in the high-temperature two-oscillator limit against $T_c/T_h$, for cycles starting at $\gab=0$, Eq.~(\ref{eq:etacl}), and with both end points free; the dashed grey line is the Carnot efficiency.}
\label{fig:fig2}
\end{figure}

Figure~\ref{fig:fig2}(a) shows the efficiency as a function of the net work per atom for the four driving protocols. The calculations are performed for $N=20$ with a stroke duration of $\tau=5$. The maximum efficiency of P1 is about $0.085$, whereas the tunneling-driven protocols P2 and P3 reach efficiencies above $0.7$. This difference can be understood from the behaviour of the normal-mode frequencies. In P2 and P3, both modes contribute positively to the net work.

The efficiency of interaction-driven cycles increases when the cycle is restricted to the region near the critical point. However, the exact results differ from those obtained with the two-oscillator model. For $N=20$, the cycle between $0.6\gst$ and $0.9\gst$ reaches an efficiency of $0.26$. Moving the cycle closer to the critical point reduces the efficiency, in contrast to the oscillator prediction.

This difference arises from the finite number of atoms. At finite $N$, the excitation gap remains nonzero at $\gst$, and the softening of the critical mode is weaker than that predicted by the two-oscillator model. The efficiency increases with the number of atoms, but the difference between the two models is still large for cycles very close to the critical point.

Interaction-driven cycles in the separated phase (P4) also perform better than P1. Their efficiency reaches about $0.59$. Thus, the performance of an interaction-driven engine depends strongly on the phase in which it operates.

\subsection{Effect of the stroke duration}

The finite-time results for P2, P3, P4 and the narrow cycles near the critical point are close to those obtained using the ideal adiabatic level map. However, this is not the case for P1.

Figure~\ref{fig:fig2}(b) shows the dependence of the efficiency on the stroke duration. For P1, the efficiency increases slowly with $\tau$. The time required to approach the ideal adiabatic value also increases with the number of atoms. For $N=20$, even at $\tau=10^4$, the efficiency remains below its ideal value.

The slow convergence is related to the small energy gaps between many-body states. Such small gaps occur both near the critical point and near the uncoupled starting point. At intermediate stroke durations, the evolution can be nearly adiabatic for the two collective modes without being adiabatic for the full many-body spectrum. In this regime, the efficiency is close to that predicted by the two-oscillator model. We find a similar behaviour when the exchange symmetry between the two species is weakly broken.

In contrast, the efficiency of P4 remains close to $0.56$ over the entire range of stroke durations considered here.

To estimate the corresponding experimental times, we use the parameters of a bosonic Josephson junction \cite{Gati2007}. For $N=30$, taking $E_J/h=3.15$~kHz and keeping $t/(gj)=20/3$ gives $g/h=2.1$~Hz. Such a weak interaction may be obtained by tuning the scattering length close to zero \cite{Spagnolli2017}. The corresponding time unit is $\hbar/g\simeq0.076$~s. A stroke duration of $\tau=5$ then corresponds to less than one second, whereas $\tau=5000$ corresponds to several minutes.

Reaching the ideal adiabatic limit of P1 may therefore be difficult under realistic experimental conditions. This example shows why finite-time calculations are important when studying many-body heat engines with small excitation gaps.

\begin{figure}[h!]
\centering
\includegraphics[width=\linewidth]{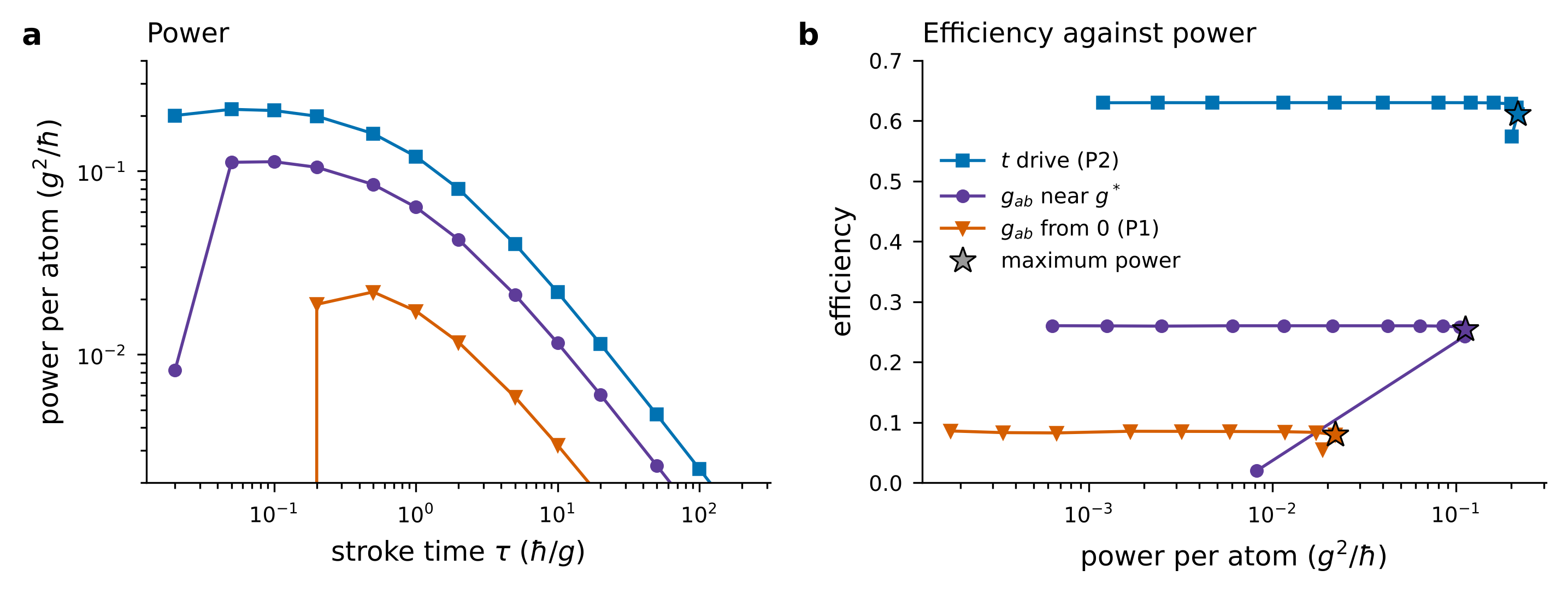}
\caption{(a) Power per atom as a function of the stroke duration and (b) efficiency as a function of power for P1, P2 and the near-critical cycle between $0.6\gst$ and $0.9\gst$. The results are obtained from finite-time dynamics for $N=20$, $T_h/T_c=50/10$ (scaled by $N/30$) and $\tau_B=1$. In P1, $\gab$ increases from zero to $0.88\gst$, while in P2, $t$ decreases to $0.3t$ at $\gab=0$. The stars indicate the maximum power of each cycle. In (b), only stroke times with positive net work are shown.}
\label{fig:power}
\end{figure}

\subsection{Power near the critical point}

It has been suggested that quantum heat engines operating near a critical point can reach high efficiency at finite power \cite{Campisi2016}. Figure~\ref{fig:power} shows the power and efficiency of P1, P2 and the near-critical cycle between $0.6\gst$ and $0.9\gst$ for $N=20$, $T_h/T_c=50/10$ and $\tau_B=1$. The maximum power per atom is $0.022$ for P1, $0.112$ for the near-critical cycle and $0.217$ for P2, in units of $g^2/\hbar$. The corresponding efficiencies at maximum power are $0.080$, $0.254$ and $0.611$. Operating near the critical point increases the maximum power by about a factor of five compared with P1. However, it reaches only about half the maximum power of P2.
For $N=20$, moving the cycle closer to the critical point (between $0.8\gst$ and $0.95\gst$, and between $0.9\gst$ and $0.99\gst$, not shown) lowers both the maximum power ($0.104$ and $0.084$) and the efficiency at maximum power ($0.207$ and $0.172$). The two-oscillator model gives a different result. In this model, the efficiency at maximum power increases from $0.301$ to $0.425$ as the cycle approaches $\gst$, but the maximum power drops for the cycle closest to $\gst$, from $0.157$ to $0.109$. Moreover, longer stroke times are needed to reach maximum power near the critical point. This is a consequence of critical slowing down. As the soft-mode frequency decreases, shorter strokes lead to excitations that reduce the net work and can even prevent engine operation.
Increasing the bath contact time to $\tau_B=10$ does not change the relative performance of the protocols. In the large-$N$ limit, critical slowing down limits the power, despite the increase in efficiency. At finite $N$, the rounding of the transition also limits the efficiency. Thus, although operating near the critical point improves the performance of interaction-driven cycles, these cycles do not perform better than the tunneling-driven cycle P2 under the conditions considered here. We do not include P4 in this comparison because its excitation gaps exceed $T_h$ and its work output is more than an order of magnitude smaller than that of P2.

\subsection{Separated-phase engine and the effective Hamiltonian}

In the separated phase, both normal-mode frequencies increase with $\gab$. There is no competition between the two modes, and the system behaves as a conventional two-oscillator engine. We describe this phase using the effective Hamiltonian derived in the Appendix.

Figure~\ref{fig:eq15}(a) compares the lowest excitation energy obtained from the effective model with the exact result for $N=30$. The two results agree well away from the critical point. In particular, the median relative error is only $1\%$ for $\gab\geq1.3\gst$. Close to $\gst$, however, the harmonic approximation fails. The soft-mode frequency vanishes at the critical point, while the exact energy gap remains finite. Just above $\gst$, the two minima are still too close for the state to be localized around either of them.
As $\gab$ increases further, the two lowest energy levels form a nearly degenerate parity doublet. We use the formation of this doublet to estimate the region where the harmonic approximation fails. This region becomes narrower as the number of atoms increases.

\begin{figure}[h!]
\centering
\includegraphics[width=\linewidth]{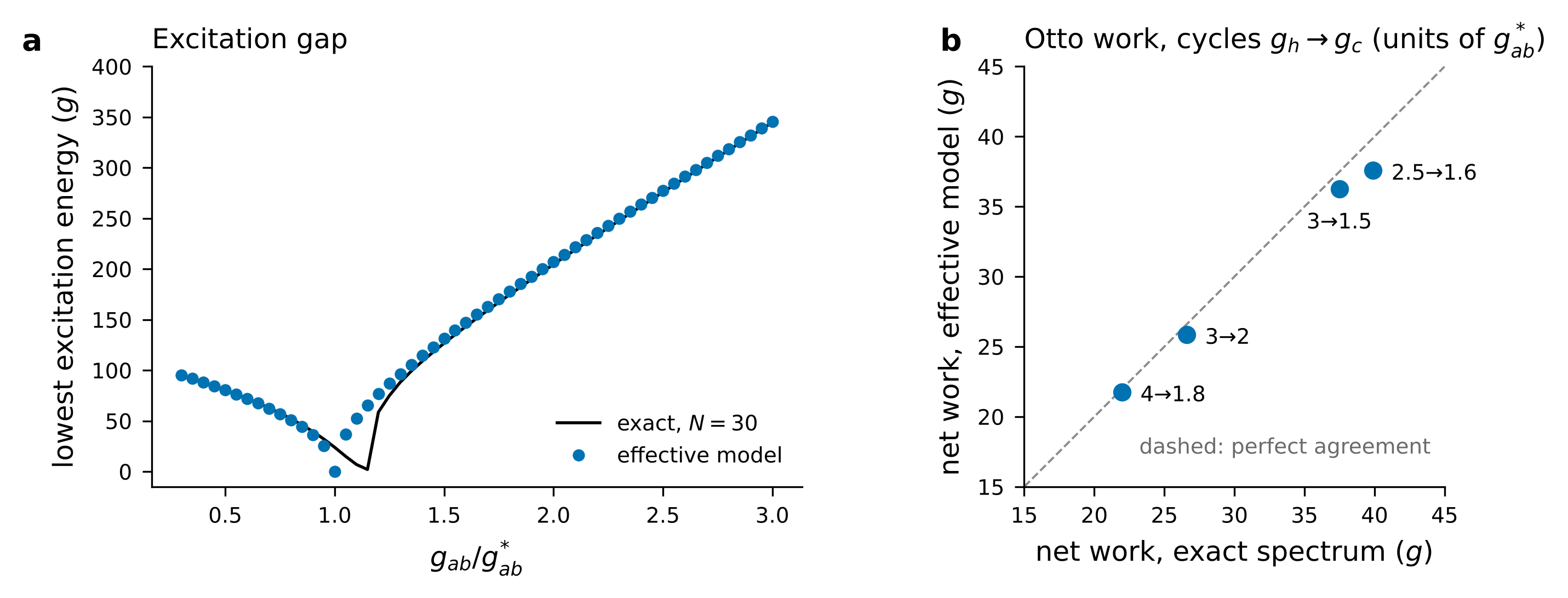}
\caption{Effective Hamiltonian of the separated phase (Appendix) compared with exact diagonalization for $N=30$, $t=100$ and $g_b=g_a$. (a) Lowest excitation energy as a function of $\gab/\gst$. Below $\gst$ the effective model reduces to the mixed-phase normal modes. Close to $\gst$ the harmonic expansion fails, and for $\gab\geq1.3\gst$ the two results agree with a median relative error of $1\%$. (b) Net work of four Otto cycles with both baths inside the separated phase ($T_h=150$ at $g_h$, $T_c=30$ at $g_c$), from the effective model and from the exact spectrum. Each point is labelled by $g_h\to g_c$ in units of $\gst$, and the dashed line marks perfect agreement.}
\label{fig:eq15}
\end{figure}

Figure~\ref{fig:eq15}(b) compares the net work of four Otto cycles operating within the separated phase for $N=30$, $T_h=150$ and $T_c=30$ (without temperature scaling). All points lie close to the diagonal. The effective model underestimates the work by $1$--$6\%$, while the efficiencies differ by at most $0.014$. The model thus describes the engine well as long as the cycle remains sufficiently far from the critical point. It cannot describe cycles that cross $\gst$, since the expansion is made around only one of the two minima. To operate the engine in the separated phase, the system can be prepared in one of the two demixed configurations by gradually increasing $\gab$ across $\gst$ in the presence of a small bias between the wells. The bias favors one of the two configurations. We do not consider the preparation dynamics here.

\section{Conclusion}
\label{sec:conclusion}

We have studied the performance of a quantum Otto engine driven by the interspecies interaction in a two-component Bose--Einstein condensate. In the mixed phase, increasing the interspecies interaction increases the frequency of one normal mode and decreases that of the other. While one mode produces work, the other acts as a refrigerator. This competition limits the efficiency of the engine. For cycles starting from uncoupled species, positive net work can be obtained in the high-temperature limit only when $T_c/T_h<1/3$.

Operating close to the critical point reduces the competition between the two modes. However, the increase in efficiency predicted by the two-oscillator model is limited by finite-size effects. The maximum power of these cycles is about half that of the tunneling-driven cycles. Moving closer to the critical point does not improve the power because of critical slowing down at large $N$ and finite-size effects at small $N$.

The situation is different in the separated phase, where both normal-mode frequencies change in the same direction. The effective Hamiltonian derived here describes the engine well away from the critical point, and the efficiency is nearly independent of the stroke duration over the range studied. For the interaction-driven cycles starting from uncoupled species, reaching the ideal adiabatic limit requires much longer stroke times as $N$ increases. For the experimental parameters considered here, these times can exceed typical condensate lifetimes. Our results also apply to the Dicke-like two-ensemble model and the two-species Bose--Hubbard dimer.

In this work, we assume complete thermalization and use a fixed ramp shape. It would be interesting to study how finite thermalization times and different ramp shapes affect the engine performance. Shortcuts to adiabaticity may also help reduce the stroke duration near the critical point \cite{Hartmann2020}. Other questions concern the dependence of the engine performance on the number of atoms, the preparation of the system in the separated phase and the realization of these cycles with different atomic species.

\section*{Appendix: Effective Hamiltonian of the separated phase}
\label{sec:appendix}

In the separated phase, we expand the Holstein--Primakoff form of Eq.~(\ref{eq:H}) around the displaced minimum and retain terms up to second order, as in Ref.~\cite{Gunay2020}. The Hamiltonian takes the form
\begin{equation}
H^{(2)}=\sum_{\alpha}\left[\omega_\alpha d_\alpha^\dagger d_\alpha+\kappa_\alpha\left(d_\alpha^\dagger+d_\alpha\right)^{2}\right]+\lambda\left(d_a^\dagger+d_a\right)\left(d_b^\dagger+d_b\right).
\end{equation}
The displacement parameters $\beta_\alpha$ are determined by minimizing the mean-field energy. We obtain
\begin{equation}
\label{eq:beta}
\frac{t_a}{j_a}+2\left[g_a-\gab\,\frac{j_b}{j_a}\sqrt{\frac{\beta_b(1-\beta_b)}{\beta_a(1-\beta_a)}}\,\right](1-2\beta_a)=0,
\end{equation}
with a similar equation for species $b$, obtained by exchanging $a$ and $b$. We define $S_a=\sqrt{\beta_a\beta_b(1-\beta_b)/(1-\beta_a)}$ and obtain $S_b$ by exchanging the species indices. The coefficients of the quadratic Hamiltonian are then
\begin{equation}
\label{eq:corrected}
\begin{aligned}
\omega_a&=t_a-2g_a j_a\beta_a+2\gab j_b S_a,\\
\kappa_a&=\frac{j_a}{2}\,g_a(1-5\beta_a)+\frac{j_b}{2}\,\gab S_a\,\frac{2-\beta_a}{1-\beta_a},\\
\lambda&=\gab\sqrt{j_a j_b}\,\frac{(1-2\beta_a)(1-2\beta_b)}{\sqrt{(1-\beta_a)(1-\beta_b)}}.
\end{aligned}
\end{equation}
The expressions for $\omega_b$ and $\kappa_b$ follow by exchanging $a$ and $b$. The normal-mode frequencies are given by
\begin{equation}
\Omega_\pm^{2}=\frac{1}{2}\left[\tilde\omega_a^{2}+\tilde\omega_b^{2}\pm\sqrt{\left(\tilde\omega_a^{2}-\tilde\omega_b^{2}\right)^{2}+16\lambda^{2}\omega_a\omega_b}\right],
\end{equation}
where $\tilde\omega_\alpha^{2}=\omega_\alpha(\omega_\alpha+4\kappa_\alpha)$.

For identical species, Eq.~(\ref{eq:beta}) gives
\begin{equation}
\beta=\frac{1}{2}\left[1-\frac{t}{2j(\gab-g)}\right].
\end{equation}
This expression also agrees well with exact diagonalization. For $N=30$ and $\gab=2\gst$, we obtain $\beta=0.2826$, while exact diagonalization gives $\beta=0.2827$.

There are some differences between the expressions derived here and those given in Ref.~\cite{Gunay2020}. The factor $j_b/j_a$ in Eq.~(\ref{eq:beta}) is missing in Eqs.~(13)--(14) of that reference. This factor is relevant only when $N_a\neq N_b$.

\end{document}